\documentclass[5p,times,twocolumn]{elsarticle}

\usepackage[T1]{fontenc}
\usepackage[utf8]{inputenc}
\usepackage{amsmath,amssymb}
\usepackage{graphicx}
\usepackage{bm}
\usepackage{booktabs}
\usepackage[colorlinks=true,linkcolor=blue,citecolor=blue,urlcolor=blue]{hyperref}
\biboptions{sort&compress}
\graphicspath{{figures/}}
\journal{Physics Letters B}

\begin{document}
\begin{frontmatter}
\title{Heavy-flavor hadrons in fluctuating radial flow}
\author[ucb,lbnl]{Lipei Du\corref{cor1}}
\ead{ldu2@lbl.gov}
\cortext[cor1]{Corresponding author}
\author[hfhf,itp]{Jiaxing Zhao}
\ead{jzhao@itp.uni-frankfurt.de}
\author[thu,lqp]{Shuzhe Shi}
\ead{shuzhe-shi@tsinghua.edu.cn}

\address[ucb]{Department of Physics, University of California, Berkeley, CA 94720, USA}
\address[lbnl]{Nuclear Science Division, Lawrence Berkeley National Laboratory, Berkeley, CA 94720, USA}
\address[hfhf]{Helmholtz Research Academy Hesse for FAIR (HFHF), GSI Helmholtz Center for Heavy Ion Physics, Campus Frankfurt, 60438 Frankfurt, Germany}
\address[itp]{Institut f\"ur Theoretische Physik, Johann Wolfgang Goethe-Universit\"at, Max-von-Laue-Stra\ss e 1, D-60438 Frankfurt am Main, Germany}
\address[thu]{Department of Physics, Tsinghua University, Beijing 100084, China}
\address[lqp]{State Key Laboratory of Low-Dimensional Quantum Physics, Tsinghua University, Beijing 100084, China}

\begin{abstract}
Event-by-event fluctuations of radial flow tilt the transverse-momentum
spectra of hadrons. ATLAS and ALICE have measured this response,
$v_0(p_T)$, for light hadrons. Heavy quarks are produced before the
medium forms and only partially equilibrate with it, so the response of
charm hadrons would probe how strongly heavy quarks couple to the medium.
A previous calculation correlated the charm-quark spectrum with the mean
transverse momentum of the same charm quarks. In a measurement, with fewer than one
reconstructed charm hadron per event on average, a reference built from the charm hadrons is either dominated
by self-correlations or limited to rare events with two or more hadrons.
We propose instead the mean transverse momentum of charged particles, as
in the light-hadron measurements. The correlation then directly measures
how charm follows the fluctuating bulk, every event with one
reconstructed charm hadron contributes, and charm and light hadrons can be measured against a common
charged-hadron reference. In an event-by-event charm transport calculation for
Pb+Pb collisions at $\sqrt{s_{NN}}=5.02$~TeV, the charm response extends
the light-hadron mass ordering at low transverse momentum. At higher
momentum it turns over at a lower kinetic energy than for light hadrons, consistent with the incomplete coupling
of charm to the medium. The correlation between the mean momentum of charm
hadrons in a momentum window and the bulk changes sign as the window
moves up: charm moves with the bulk flow at low momentum but against it
for windows starting at higher momentum. The
momentum at which this happens probes how the coupling of charm to the
medium depends on momentum.
\end{abstract}

\end{frontmatter}

\section{Introduction}
\label{sec:introduction}

Heavy-ion collisions with similar charged-particle multiplicities can differ
in the transverse size of the initial state. More compact systems develop
larger pressure gradients and tend to produce hadrons with a higher
event-wise mean transverse momentum, $[p_T]$
\cite{Broniowski:2009fm,Bozek:2012fw}; such $[p_T]$ fluctuations have been
measured and analyzed \cite{ALICE:2024apz,Du:2025tdh}; thermal photon and
dilepton spectra provide complementary probes of radial expansion
\cite{Du:2024pbd,Du:2025dot,Du:2026pvy}. The accompanying change in
the spectrum can be quantified by $v_0(p_T)$, which correlates fluctuations
in the normalized spectrum with those in $[p_T]$ \cite{Schenke:2020uqq,Parida:2024ckk}. Its
characteristic sign change reflects a redistribution of particles between
low and high $p_T$, and its mass ordering is sensitive to collective
expansion \cite{Saha:2025nyu}. ATLAS and ALICE have measured $v_0(p_T)$ for light hadrons using
a charged-particle reference separated from the spectrum in pseudorapidity
\cite{ATLAS:2025ztg,ALICE:2025iud}. At RHIC, STAR has reported
measurements in Au+Au collisions \cite{Wang:2026tvi}; at the LHC, CMS
has reported preliminary measurements in smaller systems, in pp, p+Pb,
O+O, and Ne+Ne collisions \cite{CMS:2026oug}. The hydrodynamic interpretation of the LHC data
is discussed in Ref.~\cite{Du:2025dpu}, and an analysis of CMS Open Data
at $2.76$ TeV is compared with hydrodynamics in
Ref.~\cite{Ferreira:2026gpy}.

Heavy quarks are produced early in the collision and only partially
equilibrate with the surrounding matter
\cite{Moore:2004tg,Andronic:2015wma,He:2022ywp}. The response of charm
hadrons to fluctuations in radial flow can therefore probe the coupling of
heavy quarks to the medium, complementing their nuclear modification and
anisotropic flow \cite{CMS:2017qjw,CMS:2017vhp,ALICE:2021rxa,ALICE:2020iug}. Ref.~\cite{Sambataro:2025pop} introduced this response for charm quarks
in a transport calculation, correlating their spectrum with their own
event-wise mean transverse momentum at fixed charm-quark multiplicity,
and extended it to charm hadrons through coalescence and fragmentation.
For a heavy-flavor species $H$, we call this construction the heavy-only
observable, $v_0^{H|H}(p_T)$. The heavy-flavor mean is well determined when thousands of
charm quarks are available per event. In midrapidity Pb+Pb
measurements, however, about $0.5$ (in $0$--$10\%$) and $0.1$ (in
$30$--$50\%$) $D^0\to K^-\pi^+$ decays fall in $|y|<0.5$ per event,
before detector losses \cite{ALICE:2021rxa}, so the mean number of
reconstructed $D$ mesons per event is well below one. If the same mesons determine both the spectrum and
its reference, the resulting self-correlation dominates the estimator.
Removing it with disjoint subsamples, for example separated in
pseudorapidity, requires at least two reconstructed mesons in the same
event, which are rare at such yields. In addition, measured charm spectra cover
a limited $p_T$ range, and it is not obvious how this range affects the
correlation.

The self-correlation and the need for two mesons per event can be
avoided if the reference describes the bulk medium
rather than the heavy-flavor hadrons. The charged hadrons, thousands per
event, are emitted from the same expanding medium, and their event-wise
mean transverse momentum, $[p_T]_B$, reflects its radial flow. Prompt $D$-meson yields and elliptic flow have been
measured in event classes defined by such a bulk quantity, the
second-order flow-vector magnitude $q_2$ \cite{ALICE:2018gif,ALICE:2020iug},
CMS has measured the prompt $D^0$ elliptic flow in $q_2$ intervals
\cite{CMS:2026tvp}, and fluctuations of the charm elliptic flow have been
constrained with multiparticle cumulants \cite{CMS:2021qqk}. Here we
correlate the charm-hadron spectrum with $[p_T]_B$ measured in a separate
pseudorapidity window, as in the light-hadron measurements. In this
bulk-referenced observable, $v_0^{H|B}(p_T)$, the reference is determined
precisely and independently of the $D$ mesons, so there is no
self-correlation. Every event with one reconstructed $D$ meson
contributes, rather than only the rare events with two, which uses a
much larger fraction of the recorded charm.

We study $v_0^{H|B}(p_T)$ in an event-by-event charm transport
calculation for Pb+Pb collisions at $\sqrt{s_{NN}}=5.02$ TeV. At fixed
multiplicity it agrees with the heavy-only $v_0^{H|H}(p_T)$ computed from disjoint subsamples of oversampled charm,
and it extends the light-hadron mass ordering to charm hadrons
(Sec.~\ref{subsec:reference-comparison}). The normalization
requires $v_0(p_T)$ to cross zero somewhere, at a momentum that moves
with the momentum range. In contrast, the sign of the correlation between the mean charm
momentum in a window and the bulk mean is not fixed: the charm mean moves
with the bulk for windows starting at low momentum and against it above
a critical lower cut (Sec.~\ref{subsec:acceptance}). This sign therefore depends on the
acceptance of a measurement, and the critical cut tests how the charm
response varies with momentum.
At realistic yields the conventional heavy-only estimator is dominated
by self-correlations, whereas the bulk-referenced one is not, and a
measurable $D$--bulk covariance locates the sign change; pseudo-experiments
give the number of reconstructed $D$ mesons needed
(Sec.~\ref{subsec:self-correlation}).

\section{Observables and transport framework}
\label{sec:model-and-setup}

\subsection{Heavy-only and bulk-referenced observables}
\label{subsec:definitions}

Both observables, $v_0^{H|B}(p_T)$ and $v_0^{H|H}(p_T)$, ask how the shape of an event's heavy-flavor spectrum
changes when the event has a larger mean transverse momentum. They
differ only in which mean serves as the reference. Let $f_H(p_T)$ be the
normalized transverse-momentum spectrum of a heavy-flavor species $H$
in a given event. In a binned spectrum, $f_b$ is the fraction of
particles in bin $b$, with $\sum_b f_b=1$, and $p_b$ is the central momentum of that bin. The event-wise mean transverse momentum
is $[p_T]_H$ for the heavy-flavor hadrons and $[p_T]_B$ for the charged
hadrons, which represent the bulk medium.

The event-wise mean of a finite sample fluctuates for two reasons: the
underlying spectrum differs from event to event, and a finite number of
particles samples it. We call the first contribution dynamical, and
denote by $\sigma_H$ and $\sigma_B$ the dynamical widths, i.e.\ the
event-to-event standard deviations of $[p_T]_H$ and $[p_T]_B$ without
the finite-sampling contribution.

The heavy-only observable takes the heavy-flavor mean itself as the
reference \cite{Sambataro:2025pop},
\begin{equation}
\label{eq:heavy-only}
v_0^{H|H}(p_T)
=
\frac{\mathrm{Cov}\!\left(f_H(p_T),[p_T]_H\right)}
     {\langle f_H(p_T)\rangle\,\sigma_H}.
\end{equation}
Angle brackets and covariances denote averages over events.
We write $v_0(b)$ for its value in bin $b$. If the same particles
determine both $f_H(p_T)$ and $[p_T]_H$, a particle at high $p_T$ raises
both the spectrum in its bin and the event mean, producing a covariance
even without any dynamical fluctuation. This self-correlation can be
removed by taking the spectrum and the mean from disjoint subsamples of
the same event, as we do in the calculation (Sec.~\ref{subsec:model}).

The bulk-referenced observable takes the reference from the charged
hadrons of the same collision, measured in a separate pseudorapidity
window,
\begin{equation}
\label{eq:bulk-reference}
v_0^{H|B}(p_T)
=
\frac{\mathrm{Cov}\!\left(f_H(p_T),[p_T]_B\right)}
     {\langle f_H(p_T)\rangle\,\sigma_B}.
\end{equation}
This is the light-hadron construction of
Refs.~\cite{ATLAS:2025ztg,ALICE:2025iud}, with the heavy-flavor spectrum
in place of the light-hadron spectrum. The two observables,
$v_0^{H|H}$ and $v_0^{H|B}$, coincide if the heavy-flavor and bulk means are fully and
positively correlated event by event (see
Secs.~\ref{subsec:reference-comparison} and \ref{subsec:acceptance}).

For either reference, $J\in\{H,B\}$, the event-by-event normalization
of the spectrum gives
\begin{equation}
\label{eq:normalization}
\sum_b \langle f_b\rangle\,v_0^{H|J}(b)=0
\end{equation}
[see Eq.~\eqref{eq:appendix-a1}; for light hadrons,
Refs.~\cite{Schenke:2020uqq,Parida:2024ckk,Parida:2026uak}]. An event with a larger mean has more particles at high $p_T$ and fewer
at low $p_T$, so a nonzero $v_0^{H|J}(p_T)$ must change sign over the
normalization interval. Two momentum ranges enter these definitions: the
interval over which $f_H$ is normalized, which is also the range of
$v_0^{H|J}(p_T)$ and of the sum in Eq.~\eqref{eq:normalization}, and
the interval in which $[p_T]_H$ is evaluated. They need not coincide. In
this work the $D$-meson spectrum is normalized over
$0<p_T<14\,\mathrm{GeV}$, while $[p_T]_H$ is evaluated below
$6\,\mathrm{GeV}$ unless stated otherwise (Sec.~\ref{subsec:model}).

Weighting the bins by their distance from the mean momentum instead
gives a single number for the whole spectrum, the integrated response
\cite{Schenke:2020uqq},
\begin{equation}
\label{eq:integrated-definition}
v_0^{H|J}\equiv\frac{1}{\langle[p_T]_H\rangle}\sum_b\langle f_b\rangle
\bigl(p_b-\langle[p_T]_H\rangle\bigr)\,v_0^{H|J}(b),
\end{equation}
written without an argument. By Eq.~\eqref{eq:normalization}, it equals
the uncentered sum
$\sum_b\langle f_b\rangle p_b\,v_0^{H|J}(b)/\langle[p_T]_H\rangle$. If
the spectrum is normalized over the same interval in which $[p_T]_H$ is
evaluated, a constant added to $v_0^{H|J}(p_T)$ cancels (Sec.~\ref{subsec:acceptance}). It
then reduces to
(see Eq.~\eqref{eq:appendix-a2})
\begin{equation}
\label{eq:integrated-response}
\begin{aligned}
v_0^{H|H}
&=\frac{\sigma_H}{\langle[p_T]_H\rangle},\\
v_0^{H|B}
&=\frac{\mathrm{Cov}\!\left([p_T]_H,[p_T]_B\right)}
        {\langle[p_T]_H\rangle\,\sigma_B}
 =\rho_{HB}\,v_0^{H|H},
\end{aligned}
\end{equation}
where $\rho_{HB}=\mathrm{Cov}([p_T]_H,[p_T]_B)/(\sigma_H\sigma_B)$
is the dynamical correlation coefficient between the heavy-flavor and
bulk means. The heavy-only integral is thus the relative dynamical width
of the heavy-flavor mean, and the bulk-referenced one is this width
multiplied by the signed correlation coefficient $\rho_{HB}$.

The event class affects both observables. Within a centrality class,
events still differ in their charged-particle multiplicity $N_{\rm ch}$,
and these multiplicity fluctuations also change $[p_T]$. Comparing events
with the same $N_{\rm ch}$ removes them and leaves, in the radial-flow
picture, mainly fluctuations of the initial transverse size. ATLAS does this by evaluating the
correlations in narrow $N_{\rm ch}$ intervals and presenting them in
centrality classes \cite{ATLAS:2025ztg}. In the calculation, we
instead remove the linear dependence on $N_{\rm ch}$ within each class
\cite{Schenke:2020uqq}. For each event-wise
quantity $A$, namely each bin fraction $f_b$, $[p_T]_H$, and $[p_T]_B$,
we fit a straight line $\alpha+\beta N_{\rm ch}$ to $A$ over the events
of the class and keep the residual $\delta A=A-\alpha-\beta N_{\rm ch}$
of each event. Because the residuals are uncorrelated with $N_{\rm ch}$,
a covariance within the class separates exactly as
\begin{equation}
\label{eq:nch-split}
\mathrm{Cov}(A,B)=\mathrm{Cov}(\delta A,\delta B)
+\beta_A\beta_B\,\mathrm{Var}(N_{\rm ch}),
\end{equation}
where $\beta_A$ and $\beta_B$ are the fitted slopes; the second term is
the part that varies linearly with $N_{\rm ch}$. We compute the
covariances and dynamical widths from the residuals, keeping only the
first term, so each class still yields a single value per bin, now
without the part that follows $N_{\rm ch}$. Here $N_{\rm ch}$ is the
number of charged hadrons in the acceptance of $[p_T]_B$, and the
normalizations $\langle f_b\rangle$ and $\langle[p_T]_H\rangle$ keep the
original class averages. We refer to these results as fixed $N_{\rm ch}$,
and to results computed from the original quantities, without the fit,
as including multiplicity fluctuations.

\subsection{Medium evolution and charm transport}
\label{subsec:model}

We evaluate both observables in a model in which charm quarks and the
bulk respond to the same fluctuating medium, event by event. Pb+Pb
collisions at $\sqrt{s_{NN}}=5.02\,\mathrm{TeV}$ are simulated with the
JETSCAPE framework \cite{Putschke:2019yrg}, with bulk parameters based on its Bayesian calibration
\cite{JETSCAPE:2020mzn,JETSCAPE:2020shq,JETSCAPE:2022cob}. The medium evolves from TRENTo
initial conditions \cite{Moreland:2014oya} through a free-streaming stage \cite{Liu:2015nwa}
followed by viscous hydrodynamics with MUSIC
\cite{Schenke:2010nt,Schenke:2011bn}. Charged hadrons
for the reference are sampled from the particlization surface with iSS,
200 times per hydrodynamic event, and include resonance decays
\cite{Shen:2014vra}.\footnote{The JETSCAPE calibration includes hadronic
rescattering with SMASH \cite{SMASH:2016zqf}, which we omit for the reference. The decays-only and SMASH
charged-hadron means are consistent with full correlation event by
event, and the $D^0$ $v_0(p_T)$ and $v_2$ obtained with either reference
agree within statistical uncertainties. The light-hadron $v_0(p_T)$ in
Fig.~\ref{fig:lightheavy}, which depends on the hadronic stage, is taken
from the calculation of Ref.~\cite{Du:2025dpu}, which includes SMASH.}

Charm quarks are produced at points sampled from the nuclear overlap
$T_AT_B$ of each event. Their initial momentum spectrum is a FONLL-type
spectrum \cite{Cacciari:1998it} whose shape is adjusted to the pp $D^0$ spectrum \cite{ALICE:2019nxm,CMS:2017qjw}, and each
quark carries an EPPS16 nuclear-shadowing weight \cite{Eskola:2016oht}. They
start to interact with the medium at $\tau=0.4\,\mathrm{fm}/c$ and then
follow a Langevin equation with collisional energy loss; radiative energy
loss, which becomes important at high $p_T$
\cite{Cao:2013ita,JETSCAPE:2022hcb,Guo:2026ndq}, is not included. The coupling to the medium is set
by the spatial diffusion coefficient $D_s$, a smaller value meaning a
stronger coupling, parameterized as $2\pi TD_s=d_0+k(T/T_c-1)$ for $T\geq T_c$. At
$T_c=0.165\,\mathrm{GeV}$, the quarks hadronize through Wigner-function
coalescence with thermal light quarks \cite{Fries:2008hs} or, otherwise,
fragmentation with $e^+e^-$ species fractions.
Hadronic rescattering of $D$ mesons, expected to be weaker than their interactions in the QGP \cite{He:2011yi}, is neglected in this study. The pp reference
for $R_{AA}$ fragments the same initial quarks in vacuum, with fractions
tuned to pp data and without shadowing.

The two transport parameters, $d_0$ and $k$, are fitted to ALICE measurements of
$D^0$ $R_{AA}$ \cite{ALICE:2021rxa}, $D_s/D^0$ \cite{ALICE:2021kfc}, $\Lambda_c/D^0$ \cite{ALICE:2021bib}, and $D$-meson $v_2$ \cite{ALICE:2020iug} in the
$0$--$10\%$ and $30$--$50\%$ classes for $p_T\leq 8\,\mathrm{GeV}$, giving
$d_0=0.5$ and $k=2$ (for earlier data-driven extractions of $D_s$, see
Refs.~\cite{Xu:2017obm,Rapp:2018qla}); the calibration and its residual discrepancies with
the data are given in \ref{app:b}. No fluctuation observable enters the
fit, so the $v_0$ results below are predictions of the calibrated model.
The estimator relations derived in this Letter do not depend on the
model, whereas the size of $v_0$ and the location of the sign change
do.

We analyze $270$, $320$, and $370$ hydrodynamic events in the
$0$--$10\%$, $30$--$40\%$, and $40$--$50\%$ classes. In each event we
sample $2\times10^5$ charm pairs, far more
than a real collision produces. This oversampling determines the
event-wise charm spectrum of the model with negligible noise. It also
lets us evaluate $v_0^{H|H}$ without self-correlation:
we divide the pairs by their index into two disjoint subsamples, without
any kinematic selection, correlate the spectrum
of one with $[p_T]_H$ of the other, average the two assignments, and
take $\sigma_H^2=\mathrm{Cov}([p_T]_{H,1},[p_T]_{H,2})$. This defines the
model's $v_0^{H|H}$.

Charm hadrons are taken at $|y|<1$. The upper edge of the heavy-only
reference, $6\,\mathrm{GeV}$, is chosen because the omitted radiative
energy loss matters more at higher $p_T$; extending this range should be
explored with a calculation that includes it. The bulk reference $[p_T]_B$ uses charged
hadrons with $|\eta|<2.4$ and $0.5<p_T<2\,\mathrm{GeV}$, close to the
ATLAS choice. Charm and soft hadrons are sampled separately from the
same medium, so the bulk reference contains no $D$-meson decay products,
charm partners, or jet fragments, and the charm and charged-hadron
windows can overlap in rapidity. Uncertainties are statistical, from a
delete-one jackknife over hydrodynamic events; further selections are
listed in \ref{app:b}.

\section{Results and discussion}
\label{sec:results-and-discussion}

\subsection{Reference and multiplicity dependence}
\label{subsec:reference-comparison}

\begin{figure}[t]
\centering
\includegraphics[width=0.85\linewidth]{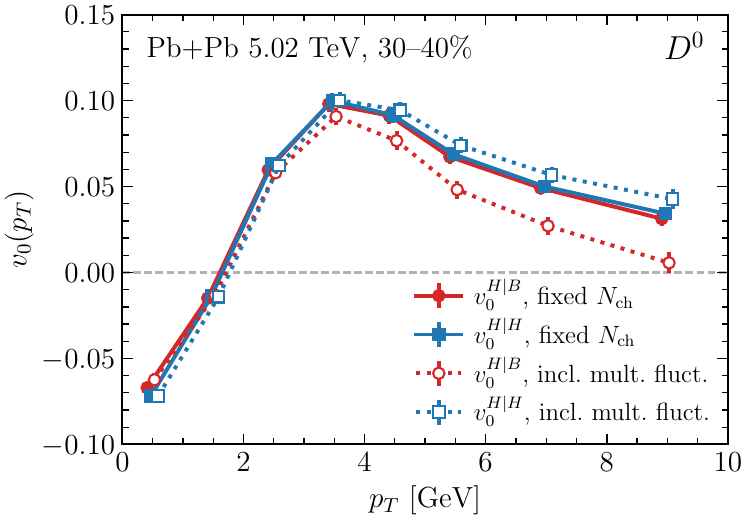}
\caption{Transverse-momentum dependence of $v_0$ for $D^0$ mesons in
the $30$--$40\%$ centrality class with a bulk reference (red circles) and
a heavy-only reference from disjoint subsamples of the oversampled charm
(blue squares). Filled symbols and solid lines use the residuals of a
linear fit in $N_{\rm ch}$ within the class (fixed $N_{\rm ch}$,
Sec.~\ref{subsec:definitions}); open symbols and dotted lines include
multiplicity fluctuations. Points are offset slightly in $p_T$ for
visibility.}
\label{fig:definitions}
\end{figure}

We first ask whether $v_0^{H|B}(p_T)$ and $v_0^{H|H}(p_T)$ measure the
same response. Here $v_0^{H|H}$ is the model result of
Sec.~\ref{subsec:model}, evaluated with the oversampled charm of each
event and disjoint subsamples, an idealization that a measurement
with about one $D$ meson per event cannot reach; the realistic case is
discussed in Sec.~\ref{subsec:self-correlation}. Figure~\ref{fig:definitions} compares the
two for the same events of one centrality class, at fixed $N_{\rm ch}$
and including multiplicity fluctuations.

At fixed $N_{\rm ch}$ and for the full spectrum ($p_{\min}=0$),
$v_0^{H|B}(p_T)$ and $v_0^{H|H}(p_T)$ agree within the uncertainties of either curve over the full $p_T$ range
[Fig.~\ref{fig:definitions}, filled symbols], and the same holds in the other two
centrality classes. The reason is that the event-wise
$D^0$ and charged-hadron means, $[p_T]_H$ and $[p_T]_B$, are strongly
correlated, with $\rho_{HB}=0.93$--$0.96$ across the three classes and
$0.92$--$0.97$ for $(d_0,k)=(0.25,4)$ and $(0.75,1)$ from the
calibration grid. If a single source of fluctuation, such as the initial
transverse size, moves both spectra together, then
$v_0^{H|B}(p_T)\simeq\rho_{HB}\,v_0^{H|H}(p_T)$ (cf.\
Refs.~\cite{Schenke:2020uqq,Du:2025hrz}); in the calculation the
difference stays below $0.004$ in every bin, consistent with a dominant
common mode, as found for light hadrons
\cite{Gardim:2019iah,Samanta:2026omo}. The two observables separate
when the lower edge of the window of $[p_T]_H$ is raised
(Sec.~\ref{subsec:acceptance}).

Including multiplicity fluctuations, $v_0^{H|H}(p_T)$ changes by less
than $0.004$ below $5\,\mathrm{GeV}$ and rises moderately above, while $v_0^{H|B}(p_T)$ falls below it at high $p_T$, by a factor of
two at $6$--$8\,\mathrm{GeV}$ in this class and by more in the other two
[Fig.~\ref{fig:definitions}, open symbols],
and $\rho_{HB}$ decreases to $0.80$--$0.87$. The difference comes from the
multiplicity term of Eq.~\eqref{eq:nch-split}, which the fixed-$N_{\rm ch}$
results omit: it lowers the bulk covariance at high $p_T$ and also
enlarges $\sigma_B$. Within a class, events with larger $N_{\rm ch}$ have a
larger bulk mean, with a correlation coefficient of $0.32$--$0.37$
between $N_{\rm ch}$ and $[p_T]_B$, but a smaller fraction $f_b$ of
$D^0$ mesons in each bin above $5\,\mathrm{GeV}$, with correlation
coefficients of $-0.5$ to $-0.7$ between $N_{\rm ch}$ and $f_b$. For
these bins $\beta_{f_b}\beta_{[p_T]_B}<0$, so the multiplicity term
lowers $\mathrm{Cov}(f_b,[p_T]_B)$. This is consistent with stronger energy loss in the hotter
medium of higher-multiplicity events. For $v_0^{H|H}$ the
multiplicity term of Eq.~\eqref{eq:nch-split} is small and has the same sign as the dynamical
covariance: the charm mean below $6\,\mathrm{GeV}$, dominated by
low-$p_T$ mesons, is only weakly correlated with $N_{\rm ch}$ ($-0.08$ to
$-0.19$), and, like the high-$p_T$ fractions, it decreases with
$N_{\rm ch}$. This is why including multiplicity fluctuations changes
$v_0^{H|H}$ only slightly. The lower values of $v_0^{H|B}$ therefore do not indicate
a poorer estimator: $v_0^{H|B}$ measures the charm response to all bulk
fluctuations in the class, from which the fixed-$N_{\rm ch}$ result
removes the part that follows $N_{\rm ch}$. A comparison with data should thus use the same
reference and treat multiplicity fluctuations in the same way, as for
the ATLAS and ALICE light-hadron data
\cite{ATLAS:2025ztg,ALICE:2025iud,Bhatta:2025oyp}.

\begin{figure}[t]
\centering
\includegraphics[width=0.85\linewidth]{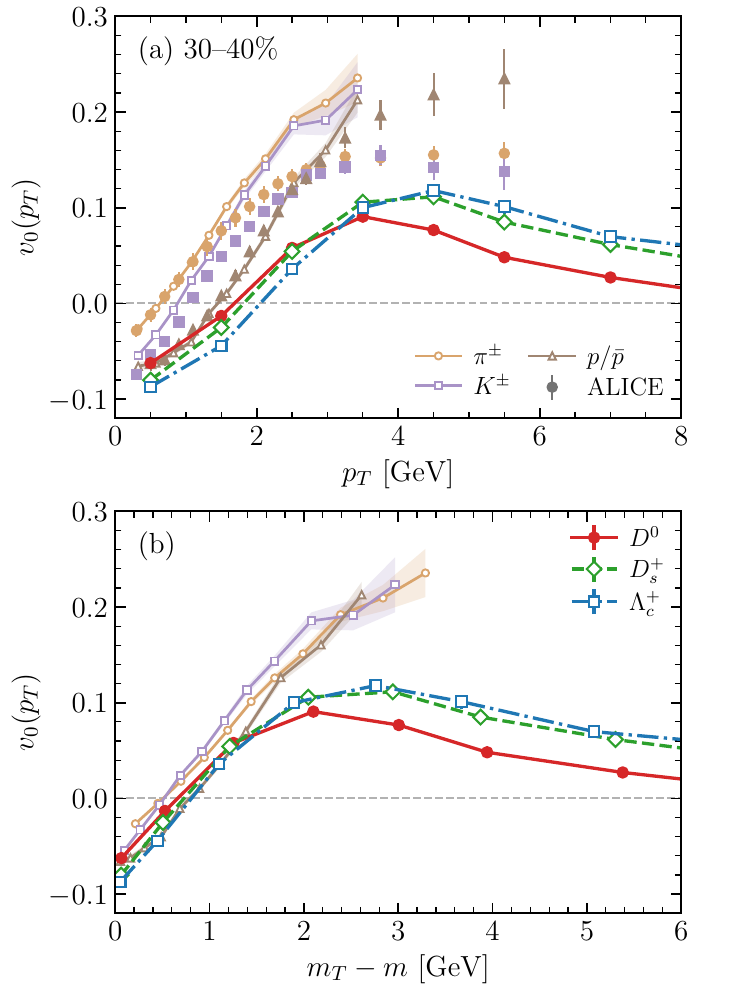}
\caption{Bulk-referenced $v_0(p_T)$ of charm hadrons ($v_0^{H|B}$; $D^0$,
$D_s^+$, $\Lambda_c^+$; large symbols) and of identified light hadrons
(lines with small open symbols) in the $30$--$40\%$ class, including multiplicity fluctuations, against (a) transverse momentum and (b) transverse kinetic energy
$m_T-m$. The charm hadrons use the reference of Sec.~\ref{subsec:model}
($|\eta|<2.4$, $0.5<p_T<2\,\mathrm{GeV}$). The light hadrons are from the
same bulk model with hadronic rescattering (iSS + SMASH) and use the
ALICE kinematic selection of Ref.~\cite{Du:2025dpu} (model output in
Ref.~\cite{Du:2025zenodo}) for both the spectra
and the charged-hadron reference, in a separate pseudorapidity
window. Filled symbols in (a): ALICE
\cite{ALICE:2025iud}, statistical and systematic uncertainties combined.
Model bands and error bars are statistical.}
\label{fig:lightheavy}
\end{figure}

Figure~\ref{fig:lightheavy} shows the $D^0$
$v_0^{H|B}(p_T)$ including multiplicity fluctuations, as in the ALICE analysis, together
with that of pions, kaons, and
protons from the same bulk model with hadronic rescattering
\cite{Du:2025dpu}, evaluated with the ALICE kinematic selection, and with the ALICE
measurement \cite{ALICE:2025iud}. The charm and light hadrons use
different reference windows (see the caption); for the $D^0$, changing the
window changes $v_0^{H|B}(p_T)$ by at most $0.005$ at $4$--$5\,\mathrm{GeV}$
(\ref{app:subsec-b2}). All species are negative at low $p_T$
and change sign near their mean transverse momentum, at about $0.6$,
$0.9$, $1.5$, and $1.7\,\mathrm{GeV}$ for $\pi$, $K$, $p$, and $D^0$,
continuing the mass ordering of the light hadrons \cite{Saha:2025nyu,Wan:2025rzg}. Against the transverse
kinetic energy $m_T-m$, the curves move much closer together
[Fig.~\ref{fig:lightheavy}(b)]: pions and kaons lie close together, and
protons lie below them by about $0.02$--$0.04$. The $D^0$
follows the proton curve up to $m_T-m\approx1.2\,\mathrm{GeV}$
($p_T\approx2.5\,\mathrm{GeV}$). It then reaches a maximum of about
$0.09$ at $p_T\approx3.5\,\mathrm{GeV}$ and decreases, whereas the
calculated light-hadron $v_0(p_T)$ still rises at the highest momenta
shown. The calculation reproduces the measured mass ordering and the
light-hadron zero crossings, but above about $1.5\,\mathrm{GeV}$ its pion
and kaon responses rise faster than the data, which level off near
$0.15$ [Fig.~\ref{fig:lightheavy}(a)].

This shape can be understood as follows. The rise of the $D^0$
$v_0^{H|B}(p_T)$ reflects the radial push that charm shares with the bulk
\cite{Sambataro:2025pop}.
The downturn indicates that this push no longer dominates the charm
spectrum at high $p_T$, where the spectrum keeps more of its initial,
power-law shape; stronger energy loss of fast charm quarks in the hotter
events with a larger $[p_T]_B$ is a possible further cause. A detailed
analysis of the mechanism is left for future work. Light-hadron measurements also show a flattening or decrease of
$v_0(p_T)$ at higher $p_T$, most pronounced in central and semicentral
Pb+Pb collisions \cite{ATLAS:2025ztg,ALICE:2025iud}. Changes in the
spectral slope \cite{Jia:2025rab} and fluctuations of the hard component
modified by jet quenching \cite{Du:2025hrz,JETSCAPE:2022jer} can both
contribute to this behavior. For charm the turnover occurs at a lower
kinetic energy, consistent with its incomplete coupling to the medium.

The heavier charm hadrons test this picture. The $D_s^+$ and
$\Lambda_c^+$ change sign at $1.8$ and $2.1\,\mathrm{GeV}$, again near
their mean transverse momenta, so the mass ordering extends through the
charm sector, and against $m_T-m$ they stay close to the proton and $D^0$
curves up to about the same kinetic energy. Below about
$3\,\mathrm{GeV}$ their $v_0^{H|B}(p_T)$ lies below that of the $D^0$;
above about $3.5\,\mathrm{GeV}$ it lies above it, peaking at
$0.11$--$0.12$ near $4.5\,\mathrm{GeV}$. In the model,
fragmentation with $e^+e^-$ species fractions produces relatively few
$D_s^+$ and $\Lambda_c^+$, so a larger fraction of them than of the
$D^0$ comes from coalescence with light quarks of the flowing medium
\cite{Plumari:2017ntm}, which
plausibly adds to their response at intermediate $p_T$. Their integrated
responses $v_0^{H|B}$ exceed that of the $D^0$ by
$15$ and $18\%$ in this class. These species predictions inherit the
model's overestimate of $D_s/D^0$ and depend on the coalescence treatment
\cite{Zhao:2023nrz,Zhao:2018jlw,Xu:2025ivv,Huang:2026whw}.

This ordering resembles that of $\pi$, $K$, and $p$ in the ALICE data
[Fig.~\ref{fig:lightheavy}(a)], although there the reversal at
intermediate $p_T$ separates baryons from mesons, as obtained with
coalescence in Refs.~\cite{Wan:2025rzg,Du:2025hrz}, whereas in the calculation a
strange charm meson joins the charm baryon, consistent with the larger
coalescence contribution to both.

\subsection{Acceptance and sign change}
\label{subsec:acceptance}

\begin{figure*}[t]
\centering
\includegraphics[width=\linewidth]{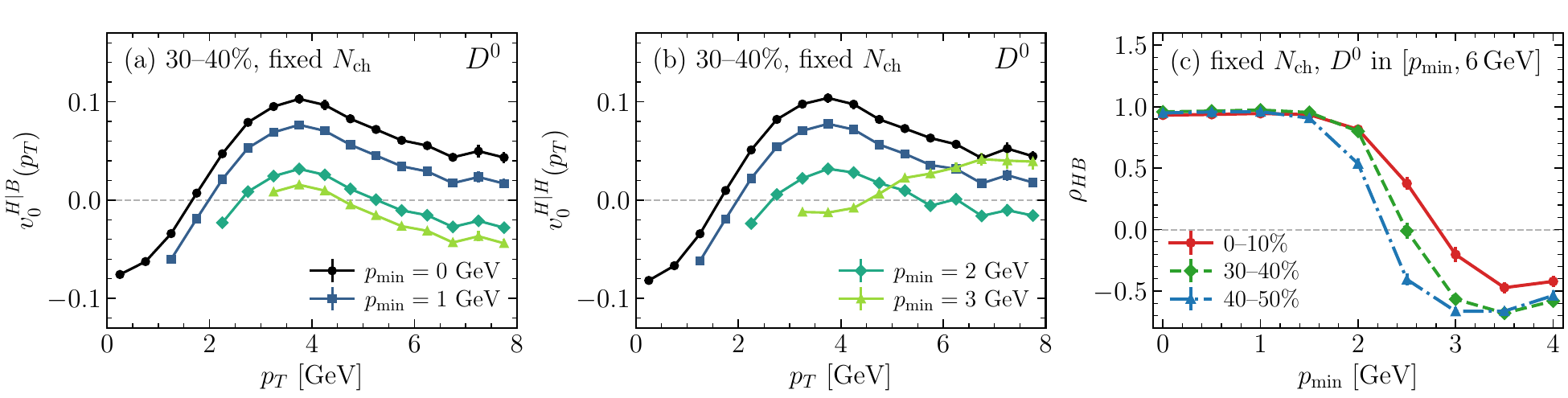}
\caption{Dependence on the lower cut $p_{\min}$ for $D^0$ mesons at fixed
$N_{\rm ch}$. (a) Bulk-referenced and (b) heavy-only $v_0(p_T)$ in the
$30$--$40\%$ class for $p_{\min}=0$--$3\,\mathrm{GeV}$; the spectrum is
normalized above $p_{\min}$, and the heavy-only reference mean is
evaluated in $[p_{\min},6\,\mathrm{GeV}]$. (c) Correlation coefficient
$\rho_{HB}$ between the charm mean in $[p_{\min},6\,\mathrm{GeV}]$ and the
bulk mean in each class. Its zero defines the critical lower cut
$p_\times$.}
\label{fig:acceptance}
\end{figure*}

Measured $D$-meson spectra start above a lower momentum threshold
$p_{\min}$. To study this cut, we normalize the model spectrum above
$p_{\min}$, still up to $14\,\mathrm{GeV}$, and evaluate the mean
transverse momentum of the $D^0$ mesons, the reference of $v_0^{H|H}$,
in the window $W=[p_{\min},p_{\max}]$, with $p_{\max}=6\,\mathrm{GeV}$
as in Sec.~\ref{subsec:definitions}. We denote this charm mean by $[p_T]_H(W)$. The cut thus
changes the spectrum in both $v_0^{H|H}(p_T)$ and $v_0^{H|B}(p_T)$, but
the reference only in $v_0^{H|H}(p_T)$, since $[p_T]_B$ is determined
from charged hadrons.

All results are at fixed $N_{\rm ch}$, where the two
observables agree for $p_{\min}=0$ because $[p_T]_H$ and $[p_T]_B$ are
strongly correlated (Sec.~\ref{subsec:reference-comparison}). Any
difference between them thus comes from the cut rather than from
multiplicity fluctuations. Figure~\ref{fig:acceptance} shows how
they separate as $p_{\min}$ is raised. In Fig.~\ref{fig:acceptance}(a),
the $v_0^{H|B}(p_T)$ curves for different $p_{\min}$ are approximately
shifted copies of one another, moving down as $p_{\min}$ increases. For
$p_{\min}=3\,\mathrm{GeV}$, $v_0^{H|B}(p_T)$ falls across $W$ and is
negative above about $4.5\,\mathrm{GeV}$. In
Fig.~\ref{fig:acceptance}(b), the $v_0^{H|H}(p_T)$ curves still resemble
shifted copies for $p_{\min}=0$ and $1\,\mathrm{GeV}$. For
$p_{\min}=2\,\mathrm{GeV}$ the curve starts to deviate: it tilts upward
and lies above $v_0^{H|B}(p_T)$ above about $4.5\,\mathrm{GeV}$. For
$p_{\min}=3\,\mathrm{GeV}$ the curve changes shape and rises across $W$,
from negative values just above the cut to positive values above
$5\,\mathrm{GeV}$. At this cut, the two observables tilt in opposite
directions.

The common shift in Fig.~\ref{fig:acceptance}(a) comes from
renormalizing the spectrum. If the reference does not change with the
cut, restricting the spectrum to a set $A$ of bins changes $v_0(p_T)$ in
all of them by the same amount, to first order in the fluctuations (see
\ref{app:a}),
\begin{equation}
\label{eq:acceptance-offset}
v_0^{\rm cut}(b)
\simeq
v_0(b)
-\frac{\sum_{c\in A}\langle f_c\rangle\,v_0(c)}
       {\sum_{c\in A}\langle f_c\rangle},
\qquad b\in A,
\end{equation}
where $v_0(b)$ and $\langle f_c\rangle$ are evaluated in the uncut
spectrum. The cut spectrum is again normalized, so its $v_0$ satisfies
Eq.~\eqref{eq:normalization} over $A$. For the cuts shown, the removed
low-$p_T$ bins contribute negatively to the uncut sum, so the curves
move down. An analogous acceptance correction improves the agreement
between the ALICE and ATLAS light-hadron measurements, which use
different lower $p_T$ thresholds
\cite{Bhatta:2025oyp,Parida:2026uak,Du:2025dpu}. It also
moves the zero of $v_0(p_T)$, which the normalization requires, so the
momentum at which $v_0(p_T)$ changes sign depends on the momentum range
of the spectrum, not only on the dynamics
\cite{Bhatta:2025oyp,Parida:2026uak}. Because the shift
changes the level of a curve but not its slope, $v_0^{H|B}(p_T)$ for
$p_{\min}=3\,\mathrm{GeV}$ in Fig.~\ref{fig:acceptance}(a) keeps the
shape of the uncut curve, which peaks near $3.5$--$4\,\mathrm{GeV}$ and
falls above it, so it falls across most of $W$. For $v_0^{H|H}(p_T)$
the cut also changes the reference, so the curves in
Fig.~\ref{fig:acceptance}(b) can change shape as well. Since
both panels use the same cut spectrum, their opposite tilts for
$p_{\min}=3\,\mathrm{GeV}$ come from the change of reference.

To quantify the tilt, we evaluate the integrated response,
Eq.~\eqref{eq:integrated-definition}, in $W$, with the spectrum
normalized within $W$ and $\mu_W=\langle[p_T]_H(W)\rangle$. It weights
$v_0(p_b)$ by $\langle f_b\rangle(p_b-\mu_W)$, so bins above $\mu_W$
count positively and bins below it negatively. These weights sum to zero
over $W$, so a constant added to $v_0(p_T)$, such as the shift from
renormalizing the spectrum, cancels. The integrated
response is therefore positive if $v_0(p_T)$ rises across $W$ and
negative if it falls. Applying
Eq.~\eqref{eq:integrated-response} in $W$ (see \ref{app:a}), with
$\langle[p_T]_H\rangle$ replaced by $\mu_W$, gives
$v_{0,W}^{H|H}=\sigma_H/\mu_W$ and
$v_{0,W}^{H|B}=\rho_{HB}\,v_{0,W}^{H|H}$, where $\sigma_H$ is now the
dynamical width of $[p_T]_H(W)$ and $\rho_{HB}$ its correlation coefficient with $[p_T]_B$. To see what each measures,
split the fluctuation of the charm mean in $W$ into a part that follows
the bulk mean and a remainder uncorrelated with it,
\[
\delta[p_T]_H(W)=\beta_W\,\delta[p_T]_B+\epsilon_W,
\qquad
\mathrm{Cov}(\epsilon_W,[p_T]_B)=0,
\]
with $\beta_W=\rho_{HB}\sigma_H/\sigma_B$. Then
\[
v_{0,W}^{H|H}=\frac{\sqrt{\beta_W^2\sigma_B^2+\mathrm{Var}(\epsilon_W)}}{\mu_W},
\qquad
v_{0,W}^{H|B}=\frac{\beta_W\,\sigma_B}{\mu_W}.
\]
$v_{0,W}^{H|H}$ measures the total dynamical fluctuation of the charm
mean in $W$, whatever its cause, and is positive for any window in which
that mean fluctuates. $v_{0,W}^{H|B}$ keeps only the part that follows
the bulk mean, with its sign: it is positive if the mean charm $p_T$ in
$W$ tends to be higher in events with a larger $[p_T]_B$, and negative
if it tends to be lower. The two nearly coincide when $\beta_W>0$ and
$\mathrm{Var}(\epsilon_W)\ll\beta_W^2\sigma_B^2$.

Figure~\ref{fig:acceptance}(c) shows $\rho_{HB}$, which has the sign of
$\beta_W$. It stays near $0.95$ up to $p_{\min}\approx1.5\,\mathrm{GeV}$,
where the two integrated responses nearly coincide, then falls,
to $0.80$ at $p_{\min}=2\,\mathrm{GeV}$ in the $30$--$40\%$ class,
and changes sign at a critical lower cut $p_\times=2.82$,
$2.49$, and $2.28\,\mathrm{GeV}$ for $D^0$ in the
$0$--$10\%$, $30$--$40\%$, and $40$--$50\%$ classes.
This crossing is not the zero of $v_0(p_T)$. That zero is
required by the normalization and moves with the cut through the common
shift, whereas the sign of $\rho_{HB}$ is not constrained by the
normalization, is insensitive to the common shift, and depends on the
window and on how the charm response to the bulk varies with momentum. The cut
$p_{\min}=3\,\mathrm{GeV}$ lies above $p_\times$, so $\beta_W<0$ there:
events with a larger $[p_T]_B$ have a smaller charm mean in $W$.
Accordingly, $v_{0,W}^{H|B}$ is negative while $v_{0,W}^{H|H}$ remains
positive, consistent with the opposite tilts of the curves for this cut
in Fig.~\ref{fig:acceptance}(a) and (b). In this window the opposite
tilts thus correspond to a charm mean that moves against the bulk. The same split
applies bin by bin,
\[
v_0^{H|H}(b)=\rho_{HB}\,v_0^{H|B}(b)
+\frac{\mathrm{Cov}(f_b,\epsilon_W)}{\langle f_b\rangle\,\sigma_H},
\]
so for $\rho_{HB}$ near unity the heavy-only curves follow the
bulk-referenced ones, including their common shift. This is why the
curves in Fig.~\ref{fig:acceptance}(b) remain shifted copies for
$p_{\min}\le1\,\mathrm{GeV}$ and start to deviate at
$p_{\min}=2\,\mathrm{GeV}$, where $\rho_{HB}$ has dropped.

This difference shows why the bulk reference is the natural choice for
studying how charm takes part in the radial expansion,
which is governed by its interactions with the medium. The sign of $v_{0,W}^{H|B}$ tells whether the charm
mean in $W$ moves with or against the bulk. At matched acceptance,
$v_{0,W}^{H|B}$ thus tests how charm transport models describe the
coupling of charm to the expanding medium. Its sign depends on the
momentum window, however, and can reverse for the same transport
dynamics. The heavy-only $v_{0,W}^{H|H}$, by contrast, depends on
$\beta_W$ only through $\beta_W^2$ and stays positive, so it cannot
tell whether the charm mean moves with or against the bulk.

Why can the sign reverse? At fixed $N_{\rm ch}$, a larger $[p_T]_B$ signals a stronger radial
expansion, which pushes charm mesons to higher $p_T$. One possible
reason why this can lower the charm mean in $W$ is migration across the
lower edge: the push moves mesons into the window from below
$p_{\min}$, below the window mean, and for high enough $p_{\min}$ this
lowers the mean by more than the push raises the momenta of the mesons
already inside. Mesons leaving across the upper edge also contribute, so
the sign belongs to the window, and its location depends on energy loss
and hadronization; a detailed analysis is left to future work. The
model has no hadronic rescattering of $D$ mesons \cite{He:2011yi},
which could move the crossing.

The crossing also depends on the species and on the window. For $D^+$
the critical cuts are nearly the same as for $D^0$, while for $D_s^+$
they are $2.9$--$3.3\,\mathrm{GeV}$, possibly reflecting the larger
coalescence contribution to the $D_s^+$ (Sec.~\ref{subsec:reference-comparison}). For $p_{\max}=10\,\mathrm{GeV}$, the
$D^0$ values are lower by $0.3$--$0.4\,\mathrm{GeV}$. Measured Pb+Pb
spectra reach this range: the $D^0$ spectra start at
$0$--$2\,\mathrm{GeV}$ \cite{ALICE:2021rxa,CMS:2017qjw}, below the $D^0$
crossing, while the ALICE $D^+$ spectra start at $2\,\mathrm{GeV}$ and
the $D^{*+}$ spectra at $3$ and $2\,\mathrm{GeV}$ in $0$--$10\%$ and
$30$--$50\%$, where the model places the $D^0$ and $D^+$ crossings
\cite{ALICE:2021rxa}. For $D_s^+$, the ALICE threshold of
$2\,\mathrm{GeV}$ \cite{ALICE:2021kfc} and the CMS anisotropic-flow
threshold of $4\,\mathrm{GeV}$ \cite{CMS:2026wim} lie on opposite sides
of the predicted crossing. 

\subsection{Self-correlations and measurement at low charm yields}
\label{subsec:self-correlation}

The heavy-only results of
Secs.~\ref{subsec:reference-comparison} and \ref{subsec:acceptance}
use disjoint subsamples of the oversampled charm, which require many
charm hadrons per event. In a measurement, the mean number of reconstructed $D$ mesons in a
given decay channel is well below one per event. An event with one meson
has nothing to split, and in practice the
same reconstructed mesons determine both the spectrum and $[p_T]_H$. We
call this the conventional heavy-only estimator, $\widehat v_0^{H|H}$,
and ask how much the self-correlation of Sec.~\ref{subsec:definitions}
distorts it.

To mimic a measurement, we construct pseudo-experiments from the model.
For each hydrodynamic event of the $30$--$40\%$ class, we draw a Poisson
number $N_D$ of $D^0$ mesons from that event's spectrum, with mean
$\langle N_D\rangle=1$, $3$, or $10$. The analysis
includes multiplicity fluctuations, as one without $N_{\rm ch}$
correction would. Each draw is a pseudo-event, a
mock collision with few mesons, and each hydrodynamic event is drawn
$400$ times. Unlike the oversampled charm of
Sec.~\ref{subsec:model}, which fills one event's spectrum, each
pseudo-event enters the covariance on its own, with its counting
fluctuations. The three values of $\langle N_D\rangle$ are illustrative scenarios
that show how the estimator changes with the yield. Measured yields are
lower: about $0.5$ $D^0\to K^-\pi^+$ decays per event, including charge
conjugates, in $|y|<0.5$ in
$0$--$10\%$ and $0.1$ in $30$--$50\%$, before detector losses
\cite{ALICE:2021rxa}. The spectrum is normalized to all drawn
mesons, while $[p_T]_H$ uses only those below $6\,\mathrm{GeV}$, which
carry $98\%$ of the yield; pseudo-events without such a meson are
dropped. The pseudo-experiments contain the
event-by-event physics of the model and the counting fluctuations of a
measurement, but no background or detector effects.

We denote quantities obtained from the drawn mesons by a hat. The
conventional estimator is Eq.~\eqref{eq:heavy-only} evaluated with
them,
\begin{equation}
\label{eq:conventional}
\widehat v_0^{H|H}(b)
=\frac{\mathrm{Cov}\bigl(\widehat f_b,\widehat{[p_T]}_H\bigr)}
       {\langle\widehat f_b\rangle\,\widehat\sigma_H},
\qquad
\widehat\sigma_H^2=\mathrm{Var}\bigl(\widehat{[p_T]}_H\bigr),
\end{equation}
which, if the spectrum and the mean use the same window, has the
integrated value
$\widehat v_0^{H|H}=\widehat\sigma_H/\langle\widehat{[p_T]}_H\rangle$.

A small sample affects this estimator through the sampled mean.
Individual $D^0$ mesons below $6\,\mathrm{GeV}$ have a spread
$s_H$ about their average $\mu_H\equiv\langle[p_T]_H\rangle$, so the
mean of $N_D$ mesons scatters about the true event mean with variance
$s_H^2/N_D$. In the $30$--$40\%$ class of the calculation,
$s_H=1.16\,\mathrm{GeV}$ and $\mu_H=1.73\,\mathrm{GeV}$. Averaged over events, with
$\alpha_D\equiv\langle 1/N_D\rangle$ over events with $N_D\geq1$, this
scatter has two consequences. First, it widens the distribution of the
reference, $\widehat\sigma_H^2\simeq\sigma_H^2+\alpha_D s_H^2$. This
sampling noise belongs to the reference alone and would remain if the
spectrum were taken from other mesons. Second, because the same mesons
fill the spectrum, the scatter is correlated with it: a meson in bin $b$
pulls the sampled mean toward $p_b$, so events with a high-$p_T$ meson
have both a harder spectrum and a higher mean, even without dynamical
fluctuations. This self-correlation adds
$\alpha_D\langle f_b\rangle(p_b-\mu_H)$ to the covariance in
Eq.~\eqref{eq:conventional}. Together (see \ref{app:a}),
\begin{equation}
\label{eq:self-correlation}
\widehat v_0^{H|H}(b)
\simeq
\frac{\sigma_H v_0^{H|H}(b)+\alpha_D(p_b-\mu_H)}
     {\sqrt{\sigma_H^2+\alpha_D s_H^2}},
\end{equation}
where $\sigma_H$ and $v_0^{H|H}(b)$ are the dynamical values. The second
term in the numerator is the self-correlation, and the second term under
the square root is the sampling noise. For Poisson-distributed $N_D$
with $\langle N_D\rangle=1$, $3$, and $10$, $\alpha_D=0.77$, $0.43$, and
$0.11$. Equation~\eqref{eq:self-correlation} assumes that the spectrum and
the mean use the same window. Here the mean uses only mesons below
$6\,\mathrm{GeV}$, which carry $98\%$ of the yield, and below
$6\,\mathrm{GeV}$ it describes the pseudo-experiments to within $3\%$
(\ref{app:a}).

\begin{figure}[t]
\centering
\includegraphics[width=0.85\linewidth]{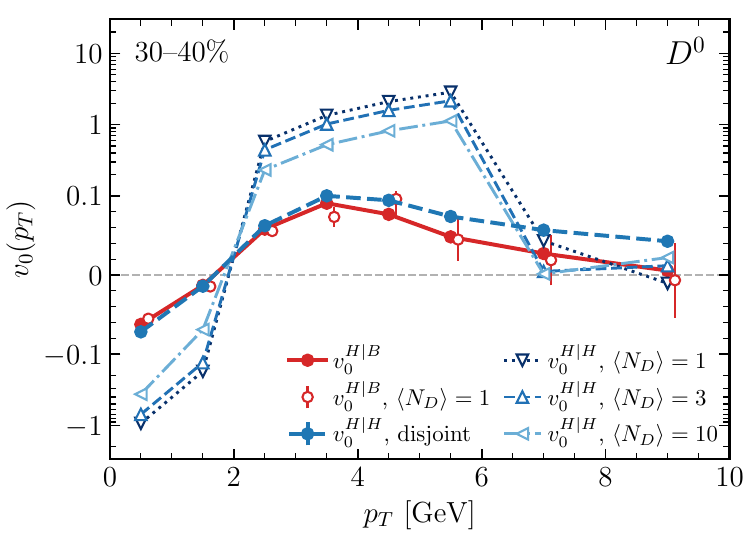}
\caption{Differential $v_0$ of $D^0$ mesons in the $30$--$40\%$ class,
including multiplicity fluctuations, with the bulk reference (red) and the heavy-only
reference (blue). Filled symbols use the full charm sample, with
disjoint subsamples for the heavy-only reference. Open symbols are
pseudo-experiments that draw a Poisson number of mesons per event, with
mean $\langle N_D\rangle$: the conventional heavy-only estimator, which
uses the same mesons for the spectrum and the reference mean, and the
bulk-referenced result for $\langle N_D\rangle=1$. The reference mean
uses only mesons below $6\,\mathrm{GeV}$, which confines the
self-correlation to that interval. The vertical axis is linear for
$|v_0|<0.1$ and logarithmic outside.}
\label{fig:self-correlation}
\end{figure}

Both terms are large because a single meson is a poor measure of the
event mean: $s_H$ is about $19$ times the dynamical width
$\sigma_H=0.062\,\mathrm{GeV}$, so the sampling variance $s_H^2/N_D$
falls to $\sigma_H^2$ only for $N_D\approx(s_H/\sigma_H)^2\approx350$
mesons per event. For matched
windows (\ref{app:a}), the integrated value becomes
\begin{equation}
\label{eq:measured-fluctuation}
\widehat v_0^{H|H}
\simeq
\sqrt{\bigl(v_0^{H|H}\bigr)^2+\alpha_D\,\frac{s_H^2}{\mu_H^2}},
\end{equation}
with the dynamical value $v_0^{H|H}=\sigma_H/\mu_H=0.036$; for the
three yields this gives $0.59$, $0.44$, and $0.23$. Well below $350$
mesons, Eq.~\eqref{eq:self-correlation} reduces to
$\sqrt{\alpha_D}\,(p_b-\mu_H)/s_H$, independent of the dynamical
response. The open blue symbols in Fig.~\ref{fig:self-correlation} show
this: they have the sign pattern of the dynamical result (filled blue),
negative below $\mu_H$ and positive above it, but in the
$3$--$4\,\mathrm{GeV}$ bin they reach $0.5$--$1.3$ for the three
yields, compared with $0.10$ from disjoint subsamples, an inflation by a
factor of $5$--$14$. Since $\alpha_D\to1$ at small yields, the
inflation at the measured yields, below $\langle N_D\rangle=1$, is at
least as large as for $\langle N_D\rangle=1$.

Removing the self-correlation
with disjoint subsamples needs at least two reconstructed mesons in the
same event, and the number of such events falls quadratically with the
mean yield. In those events the mean of each subsample is dominated by sampling
noise, so $\sigma_H^2$ is resolved only from a very large number of
events. The two mesons can also come from the same
$c\bar c$ pair, whose momenta are correlated from production; a
pseudorapidity gap between the subsamples reduces this correlation but
does not remove it.

The bulk reference $[p_T]_B$ is determined from a separate sample of
charged tracks, so it has no self-correlation with the charm spectrum,
and a single reconstructed $D$ meson can contribute to
$v_0^{H|B}(p_T)$. Correlating the same pseudo-events with the bulk mean
instead of the meson mean demonstrates this
(Fig.~\ref{fig:self-correlation}, open red circles). For
$\langle N_D\rangle=1$, about $8\times10^4$ pseudo-events with at least
one $D^0$, $1.3\times10^5$ mesons in all, reproduce
the full-statistics $v_0^{H|B}(p_T)$ within $1.3$ standard deviations in
every bin, with an uncertainty of $\pm0.012$ at $3$--$4\,\mathrm{GeV}$;
$\langle N_D\rangle=3$ and $10$ agree equally well. With the bulk reference, the counting fluctuations of the reconstructed
mesons thus add statistical noise but no self-correlation. Within the
statistical precision the result is unbiased; weighting events by their
charm yield is discussed in \ref{app:subsec-b2}.

Locating the sign change of Sec.~\ref{subsec:acceptance} requires only the
sign of $\rho_{HB}$, that of its numerator. With about one meson per
event $\sigma_H$ cannot be measured, but the numerator can:
pair the $p_T$ of each reconstructed meson in
$W=[p_{\min},6\,\mathrm{GeV}]$ with the $[p_T]_B$ of its event and
compute their covariance over all mesons, divided by $\sigma_B$
[Eq.~\eqref{eq:appendix-c}]. This $D$--bulk covariance $C$ equals
$\rho_{HB}\sigma_H$, up to the weighting of events by their charm
yield, and changes sign within $0.03\,\mathrm{GeV}$ of $p_\times$. In pseudo-experiments with counting statistics
only (\ref{app:subsec-b2}), $M=10^5$ reconstructed $D^0$ mesons per class
give $v_0^{H|B}(p_T)$ at fixed $N_{\rm ch}$ to $\pm0.010$--$0.012$ at
$3$--$4\,\mathrm{GeV}$, $6$--$10$ standard deviations from zero, and
find the zero of $C$ in $90$--$96\%$ of the replicas, with a spread of
$0.3$--$0.4\,\mathrm{GeV}$; the uncertainties scale as $1/\sqrt{M}$.

\section{Summary}
\label{sec:summary}

We have proposed to measure the radial-flow response of charm hadrons,
$v_0(p_T)$, against the mean transverse momentum of charged hadrons,
$[p_T]_B$, as in the light-hadron measurements, and studied it in an
event-by-event charm transport calculation for Pb+Pb collisions at
$\sqrt{s_{NN}}=5.02$ TeV. At fixed $N_{\rm ch}$, the bulk-referenced
$v_0^{H|B}(p_T)$ of $D^0$ mesons agrees with the
heavy-only $v_0^{H|H}(p_T)$ computed from disjoint subsamples of
oversampled charm, because the charm and bulk means are
strongly correlated, consistent with a dominant common radial-flow mode.
Including multiplicity fluctuations lowers $v_0^{H|B}(p_T)$ at high
$p_T$, by a factor of two or more at $6$--$8\,\mathrm{GeV}$, while
$v_0^{H|H}(p_T)$ changes little, so a comparison with data must treat
multiplicity in the same way.

Compared with light hadrons from the same medium, charm hadrons
continue the mass ordering: all species change sign near their mean
$p_T$. Against transverse kinetic energy the $D^0$ follows the proton up
to $m_T-m\approx1.2\,\mathrm{GeV}$, then turns over, with a maximum of
about $0.09$ near $p_T\approx3.5\,\mathrm{GeV}$, at a lower kinetic
energy than the light hadrons, consistent with the incomplete coupling
of charm to the medium. The $D_s^+$ and $\Lambda_c^+$, which in the model receive a larger
coalescence contribution than the $D^0$, lie above the $D^0$ at intermediate $p_T$, so
their response is sensitive to hadronization.

The momentum window of the charm mean matters. Restricting the spectrum
shifts $v_0(p_T)$ by a constant, to first order and for a fixed
reference, which moves its zero but cancels in the integrated response.
The normalization requires $v_0(p_T)$ to cross zero
somewhere in the window, but it does not fix the sign of the integrated
$v_{0,W}^{H|B}$. For a window ending at
$6\,\mathrm{GeV}$, it changes sign when the lower cut passes
$2.3$--$3.3\,\mathrm{GeV}$, depending on species and centrality: above
this cut the charm mean in the window moves against the bulk, whereas
$v_{0,W}^{H|H}$ stays positive. Lower cuts of existing $D$-meson
measurements lie on both sides of this crossing, so model--data
comparisons must match the acceptance, and its location tests how the
charm response varies with momentum, set by energy loss, diffusion, and
hadronization, beyond the size of $v_0$; we leave the mechanism to
future work.

At realistic yields, the conventional heavy-only estimator, with the
same mesons in the spectrum and the reference, is dominated by
self-correlations, which inflate it by factors of $5$--$14$ at
$3$--$4\,\mathrm{GeV}$ for illustrative yields of one to ten $D^0$
mesons per event, all above the measured yields. The bulk reference has
no self-correlation, and a single reconstructed $D$ meson contributes.
In pseudo-experiments with counting statistics only, about $10^5$
signal-equivalent $D^0$ mesons per centrality class resolve
$v_0^{H|B}(p_T)$ near its maximum and, through the $D$--bulk
covariance, locate the crossing to $0.3$--$0.4\,\mathrm{GeV}$; $10^6$
mesons improve this to $0.1$--$0.2\,\mathrm{GeV}$. Such a measurement
would test the sign change against the model and constrain how charm
responds to radial-flow fluctuations.

\section*{Acknowledgments}
L.D. was supported in part by the U.S. Department of Energy, Office of Science, Office of Nuclear Physics, under Contract No.~DE-AC02-05CH11231.
J.Z. is supported by the Deutsche Forschungsgemeinschaft (DFG) through the grant CRC-TR 211 ``Strong-interaction matter under extreme conditions'' (Project number 315477589-TRR 211).
S.S. is supported by the NSFC under Grant No.~12575143, the National Key Research and Development Program of China under Contract No.~2024YFA1610700, and Tsinghua University under Grant Nos.~04200500123, 531205006, and 533305009.
Computations were performed on resources of the Ohio Supercomputer Center.

\section*{Declaration of generative AI and AI-assisted technologies}
During the preparation of this work, the authors used Claude Code (Opus~5.5) to couple a heavy-flavor transport code to the public JETSCAPE framework (v3.7) in a workflow for event generation, and to assist with drafting the manuscript and improving its grammar and clarity.
After using this tool, the authors reviewed and edited the content as needed and take full responsibility for the content of the published article.

\appendix
\renewcommand{\theHfigure}{app.\thefigure}
\section{Derivations}
\label{app:a}
\setcounter{figure}{0}

This appendix derives the relations used in the main text and checks
the approximate ones in the transport calculation. We
write $f_b$ for the fraction of particles of species $H$ in bin $b$ of
an event and $p_b$ for the central momentum of that bin, so
that $[p_T]_H=\sum_b f_b p_b$ when the spectrum and the mean use the
same interval. In the calculation the spectrum is
normalized over $0$--$14\,\mathrm{GeV}$ and the mean uses only bins
below $6\,\mathrm{GeV}$ (Sec.~\ref{subsec:definitions}); relations that
require a common interval are evaluated with the spectrum normalized in
$W$ (Sec.~\ref{subsec:acceptance}). The reference is $[p_T]_J$, with $J=H$ (heavy-only) or
$J=B$ (bulk-referenced). At fixed $N_{\rm ch}$, all covariances and
widths are evaluated with the multiplicity residuals of Eq.~\eqref{eq:nch-split} (Sec.~\ref{subsec:definitions}).

\emph{Normalization and integrated response.}
The normalization of each event's spectrum constrains $v_0(p_T)$ and
relates its momentum moment to the reference. Multiplying the differential observable by
$\langle f_b\rangle\sigma_J$ and summing over bins gives
\begin{equation}
\label{eq:appendix-a1}
\sum_b \langle f_b\rangle\,v_0^{H|J}(b)\,\sigma_J
=\mathrm{Cov}\!\left(\sum_b f_b,[p_T]_J\right)=0,
\end{equation}
since $\sum_b f_b=1$ in every event \cite{Schenke:2020uqq,Parida:2024ckk,Parida:2026uak}. Weighting the sum by $p_b$
instead gives
\begin{equation}
\label{eq:appendix-a2}
\sum_b \langle f_b\rangle\,p_b\,v_0^{H|J}(b)
=
\frac{\mathrm{Cov}([p_T]_H,[p_T]_J)}{\sigma_J}.
\end{equation}
Dividing by $\langle[p_T]_H\rangle$ gives
Eq.~\eqref{eq:integrated-response} \cite{Schenke:2020uqq,Parida:2026uak}: the covariance is $\sigma_H^2$
for $J=H$ and $\rho_{HB}\sigma_H\sigma_B$ for $J=B$.

\emph{Offset from spectrum renormalization.}
Restricting the spectrum to the set $A$ of bins above $p_{\min}$
changes each fraction to $f^{\rm cut}_b=f_b/F$, where
$F=\sum_{c\in A}f_c$ is the retained fraction of the event. To first order in the
fluctuations, $\delta f^{\rm cut}_b/\langle f^{\rm cut}_b\rangle\simeq
\delta f_b/\langle f_b\rangle-\delta F/\langle F\rangle$. At fixed
reference, the first term reproduces the uncut $v_0^{H|J}(b)$, and the
second subtracts the same quantity in every retained bin, namely the
spectrum-weighted average of the uncut $v_0^{H|J}$ over the retained
bins [Eq.~\eqref{eq:acceptance-offset}], the constant shift found for light hadrons in Refs.~\cite{Bhatta:2025oyp,Parida:2026uak}.

\emph{Centered momentum moment.}
Now let both the spectrum and the charm mean be restricted to
$W=[p_{\min},p_{\max}]$, with fractions $f'_b$ normalized in $W$,
$[p_T]_H(W)=\sum_{b\in W}f'_b p_b$, and $\mu_W=\langle[p_T]_H(W)\rangle$.
Equations~\eqref{eq:appendix-a1} and \eqref{eq:appendix-a2}
hold for these fractions, with $[p_T]_H$ replaced by $[p_T]_H(W)$ for
$J=H$ and the bulk mean unchanged for $J=B$. Together they give the
centered moment $\sum_{b\in W}\langle f'_b\rangle(p_b-\mu_W)\,
v_0^{H|J}(b)=\mu_W v_{0,W}^{H|J}$, equal to $\sigma_H$ or
$\rho_{HB}\sigma_H$ with $\sigma_H$ evaluated in $W$. The weights
$\langle f'_b\rangle(p_b-\mu_W)$ sum to zero over $W$. A constant
added to $v_0^{H|J}(b)$ in every bin of $W$, such as the shift from
renormalizing the spectrum [Eq.~\eqref{eq:acceptance-offset}], therefore
drops out of the left-hand side (cf.\ Ref.~\cite{Bhatta:2025oyp}).

\emph{$D$--bulk covariance.}
With about one reconstructed meson per event, $\sigma_H$, and therefore
$\rho_{HB}$, cannot be measured (Sec.~\ref{subsec:self-correlation}), but
the numerator of $\rho_{HB}$ can. Section~\ref{subsec:self-correlation} uses
\begin{equation}
\label{eq:appendix-c}
C=\frac{1}{\sigma_B}\,\frac{1}{N}\sum_{i}\bigl(p_{T,i}-\bar p_T\bigr)\,
\delta[p_T]_{B,e(i)},
\end{equation}
where the sum runs over the $N$ reconstructed mesons in $W$, $e(i)$ is
the event of meson $i$, $\bar p_T$ is their mean momentum, and
$\delta[p_T]_B$ is the deviation of the event's bulk mean from its
average over mesons. Grouping the mesons by event, with $n_e$ of them in
event $e$, gives
\begin{equation}
C=\frac{\sum_e n_e\,\delta[p_T]_{H,e}(W)\,\delta[p_T]_{B,e}}
       {\sigma_B\sum_e n_e}.
\end{equation}
Here $[p_T]_{H,e}(W)$ is the mean of the event's mesons. Because
$[p_T]_B$ is determined from other particles, the sampling scatter of
this mean does not correlate with $\delta[p_T]_B$; averaged over that
scatter, it is replaced by the event's underlying charm mean in $W$. For
equal $n_e$, $C$ therefore reduces to
$\mathrm{Cov}([p_T]_H(W),[p_T]_B)/\sigma_B=\rho_{HB}\sigma_H$, which has
the sign of $\rho_{HB}$. Unequal $n_e$ weight events by their charm
yield, which moves the zero of $C$ by less than $0.03\,\mathrm{GeV}$
(\ref{app:subsec-b2}).

\emph{Self-correlations from finite charm yields.}
We derive Eqs.~\eqref{eq:measured-fluctuation} and
\eqref{eq:self-correlation}. Consider an event whose underlying spectrum
has bin probabilities $\pi_b$ and mean $m=\sum_b\pi_b p_b$. If $n_b$ of
its $N_D\geq1$ reconstructed mesons fall in bin $b$, the sampled
fractions $\widehat f_b=n_b/N_D$ are multinomial. Their mean
$\widehat m=\sum_b\widehat f_b p_b$ then has a sampling variance
$s_e^2/N_D$ about $m$, where $s_e$ is the momentum spread of single
mesons in that event, and a sampling covariance $\pi_b(p_b-m)/N_D$ with
$\widehat f_b$. Averaging over events, with $\alpha_D$ the mean of
$1/N_D$ over events with $N_D\geq1$, and replacing $s_e$ and
$\pi_b(p_b-m)$ by their averages $s_H$ and $\langle
f_b\rangle(p_b-\mu_H)$,
\begin{equation}
\label{eq:appendix-a4}
\begin{aligned}
\mathrm{Var}(\widehat m)&\simeq \sigma_H^2+\alpha_D s_H^2,\\
\mathrm{Cov}(\widehat f_b,\widehat m)&\simeq \mathrm{Cov}(\pi_b,m)
       +\alpha_D\langle f_b\rangle(p_b-\mu_H),
\end{aligned}
\end{equation}
where the first terms are the dynamical contributions.
The derivation assumes that the spectrum and the mean use
the same window; in Fig.~\ref{fig:self-correlation} the mean uses only
mesons below $6\,\mathrm{GeV}$, and the agreement quoted below tests this
approximation. The first relation gives the width of the reference, and
inserting both into Eq.~\eqref{eq:conventional} gives
Eq.~\eqref{eq:self-correlation}. Summing it with weights
$\langle f_b\rangle p_b/\mu_H$ gives Eq.~\eqref{eq:measured-fluctuation}.
Eq.~\eqref{eq:measured-fluctuation} agrees with the pseudo-experiments
to within $1\%$, and Eq.~\eqref{eq:self-correlation} to within $3\%$
in every bin below $6\,\mathrm{GeV}$. The sampling covariance is absent
for the bulk reference, whose sample is disjoint from the charm
sample. Finite-multiplicity contributions of this kind, and their removal with self-correlation-free correlators or subevents, are discussed for light hadrons in Refs.~\cite{Schenke:2020uqq,Parida:2024ckk,Bhatta:2025oyp}.

\section{Transport calibration and analysis selections}
\label{app:b}

\begin{figure*}[!tb]
\renewcommand{\thefigure}{B.\arabic{figure}}\setcounter{figure}{0}
\centering
\includegraphics[width=\linewidth]{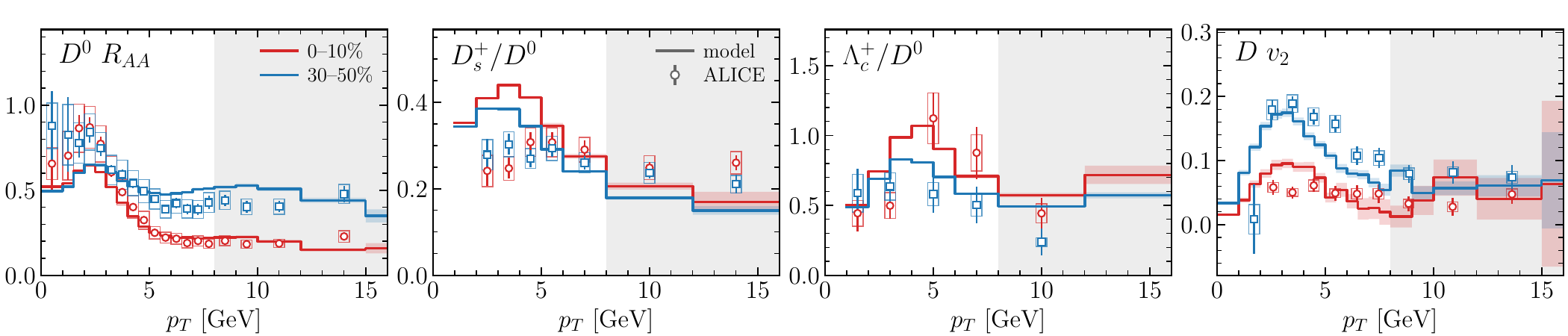}
\caption{Best-fit transport calculation, $(d_0,k)=(0.5,2)$, compared
with the ALICE measurements in the $0$--$10\%$ (red) and $30$--$50\%$
(blue) classes. Steps and bands show the model and its statistical
uncertainty; open symbols with error bars and boxes show the data with
their statistical and systematic uncertainties. The shaded region above $8\,\mathrm{GeV}$
is excluded from the fit. The $30$--$50\%$ model sample combines the
$30$--$40\%$ and $40$--$50\%$ events.}
\label{fig:appendix-b1}
\end{figure*}

\subsection{Model and calibration}
\label{app:subsec-b1}

The bulk parameters are fixed to the parameter set of Table~1 of
Ref.~\cite{JETSCAPE:2022cob}, with its $5.02$ TeV settings, which is based
on the JETSCAPE Bayesian calibration
\cite{JETSCAPE:2020mzn,JETSCAPE:2020shq}; the effect
of fixing the medium in a hard-probe inference is studied in
Ref.~\cite{Du:2026xcb}. TRENTo
initial conditions \cite{Moreland:2014oya} free stream \cite{Liu:2015nwa} until
$\tau_s\simeq 1.5\,\mathrm{fm}/c$ and then evolve with
$(2+1)$-dimensional viscous hydrodynamics in MUSIC
\cite{Schenke:2010nt,Schenke:2011bn}. Particlization
at $T_{\rm sw}=0.136\,\mathrm{GeV}$ uses Grad viscous corrections; soft
hadrons are sampled 200 times per event with iSS and decayed without
hadronic rescattering \cite{Shen:2014vra}. The medium is boost
invariant: its temperature and transverse flow depend only on $\tau$
and the transverse position, and its longitudinal flow is the Bjorken
flow $v_z=z/t$. A charm quark at any space-time rapidity $\eta_s$
therefore sees the temperature and transverse flow of its event at
$\eta_s=0$, boosted with the Bjorken flow, so charm sampled over a range
of rapidities moves through the same transverse medium. During the
free-streaming stage of the medium, the temperature follows from the
Landau-matched energy density.

In each event, $2\times10^5$ $c\bar c$ pairs are sampled from
$T_A T_B$, uniformly in rapidity over $|y|<2$, with a FONLL-type
$p_T$ spectrum \cite{Cacciari:1998it} corrected to the shape of the pp $D^0$ spectrum \cite{ALICE:2019nxm,CMS:2017qjw}. The
same initial spectrum is used for the pp reference; only the Pb+Pb
hadrons carry the central EPPS16 shadowing weight of their parent quark,
evaluated at its initial $p_T$ \cite{Eskola:2016oht}. From
$\tau_i=0.4\,\mathrm{fm}/c$, the quarks follow a Langevin equation
\cite{Moore:2004tg,Das:2013kea}, with collisional energy loss only. In
the local rest frame of the fluid, the momentum of a quark with energy
$E$ is updated in each time step $\Delta t$ in the pre-point It\^o
discretization,
\begin{equation}
\label{eq:appendix-langevin}
\mathbf p(t+\Delta t)=\mathbf p(t)-\gamma\,\mathbf p(t)\,\Delta t
+\boldsymbol\xi\sqrt{\Delta t},
\qquad
\langle\xi_i\xi_j\rangle=\kappa\,\delta_{ij},
\end{equation}
where $\xi$ is Gaussian white noise with momentum-diffusion coefficient
$\kappa$, and the drag coefficient follows from the fluctuation--dissipation
relation, $\gamma=\kappa/(2TE)$. The momentum diffusion is related to
the spatial diffusion coefficient by $\kappa=2T^2/D_s=4\pi T^3/(2\pi T D_s)$. The spatial diffusion coefficient is
parameterized by its value $d_0$ at $T_c$ and a slope $k$,
\begin{equation}
\label{eq:appendix-b1}
2\pi T D_s(T)=d_0+k\,\max\!\left(T/T_c-1,\,0\right).
\end{equation}
At $T<T_c=0.165\,\mathrm{GeV}$, the quark hadronizes in the local rest
frame. In coalescence \cite{Fries:2008hs}, the probability $P_h(p)$ that
a quark of momentum $p$ forms a hadron of species $h$ is its overlap with thermal
light quarks at $T_c$, or with light diquarks for baryons, weighted by a
Gaussian Wigner function of the relative momentum $q$, $\exp(-q^2\sigma^2)$,
with size parameter $\sigma\simeq0.73\,\mathrm{fm}$ and by statistical and resonance factors.
The total coalescence probability is normalized so that a quark at rest
always coalesces \cite{Song:2026ayf}, $P_{\rm coal}(p)=\sum_h P_h(p)/\sum_h P_h(0)$, and
falls with momentum ($0.63$ at $2\,\mathrm{GeV}$, $0.20$ at
$6\,\mathrm{GeV}$). A coalescing quark picks a species with weights
$P_h(p)$; the others fragment with $e^+e^-$ species fractions and Peterson
fragmentation \cite{Peterson:1982ak} ($\varepsilon=0.1$ for mesons, $0.39$ for baryons, the latter fitted to the ALICE pp $\Lambda_c/D^0$ ratio \cite{ALICE:2020wfu}).
There is no hadronic stage for charm. The pp baseline for $R_{AA}$
uses vacuum fragmentation of the same quarks with the ALICE pp species
fractions \cite{ALICE:2021dhb} and the same Peterson parameters.

The two transport parameters are fitted to ALICE data for
$p_T\leq 8\,\mathrm{GeV}$ in $0$--$10\%$ and $30$--$50\%$: $D^0$ $R_{AA}$
\cite{ALICE:2021rxa}, $D_s/D^0$ \cite{ALICE:2021kfc}, $\Lambda_c/D^0$
\cite{ALICE:2021bib}, and $D$-meson $v_2$ \cite{ALICE:2020iug}. The best
fit, $d_0=0.5$ and $k=2$ ($2\pi TD_s=0.92$ at $0.2\,\mathrm{GeV}$ and
$2.1$ at $0.3\,\mathrm{GeV}$), is compared with the data in
Fig.~\ref{fig:appendix-b1}. The largest discrepancies are an
overestimate of $D_s/D^0$ at $2$--$5\,\mathrm{GeV}$, mostly in
$0$--$10\%$, and an underestimate of $D^0$ $R_{AA}$ below
$2\,\mathrm{GeV}$ in $30$--$50\%$. All $v_0$ results use this parameter
set, except the coupling check in Sec.~\ref{subsec:reference-comparison}; transport-parameter uncertainties are not propagated.

\subsection{Particle selections and sampling}
\label{app:subsec-b2}

Charm hadrons at $|y|<1$ carry the EPPS16 weight of their parent
quark; particles and antiparticles are combined, and excited states
contribute with the momentum of the hadron formed at $T_c$. The
differential analysis uses $1\,\mathrm{GeV}$ bins up to
$6\,\mathrm{GeV}$ and the intervals $6$--$8$, $8$--$10$, and
$10$--$14\,\mathrm{GeV}$; the acceptance study uses
$0.5\,\mathrm{GeV}$ bins below $8\,\mathrm{GeV}$. Even- and
odd-indexed charm pairs form the two heavy-only subsamples, with the $c$
and $\bar c$ of a pair in the same subsample. The split is made after
transport, by pair index only; since the quarks propagate independently
in the same medium, both subsamples sample the same event-wise
spectrum. The bulk
reference pools the 200 soft samples of each event, with $N_{\rm ch}$
counted in the same window; an alternative reference uses $|\eta|<0.8$
and $0.2<p_T<3\,\mathrm{GeV}$. $\sigma_B^2$ is the event-by-event
variance of this oversampled mean, to which finite sampling
contributes about $0.1\%$.

In the pseudo-experiments, draws from the same event share its bulk
reference, which is treated as exact. In the
pseudo-events of Fig.~\ref{fig:self-correlation}, the same mesons give the pseudo-event's spectrum and its mean
below $6\,\mathrm{GeV}$, without any subsample split, and
Eq.~\eqref{eq:heavy-only} is evaluated over all pseudo-events with
equal weight, using the full event-to-event width of the sampled mean
in place of $\sigma_H$. For the bulk-referenced points, the same
pseudo-events are correlated with the bulk mean of their hydrodynamic
event, with jackknife uncertainties over hydrodynamic events.

For the statistical estimates of
Sec.~\ref{subsec:self-correlation}, $M$ mesons are assigned to events in
proportion to their expected yields, $N_{\rm coll}$ times the $D^0$ yield
per charm pair, given momenta from that event's spectrum, and paired with
its bulk mean; 400 replicas are used for the crossing and 200 for the
per-bin uncertainties. For the differential response the mesons fill the
spectrum up to $14\,\mathrm{GeV}$; for the crossing only mesons below
$6\,\mathrm{GeV}$ enter, and $M$ counts these. Combinatorial
background and efficiency are not included; applied to data, $M$ is the
signal-equivalent count. Averaged over replicas, the pseudo-experiments
reproduce the yield-weighted model $v_0^{H|B}(p_T)$ and, for
$M\geq10^5$, the zero of the yield-weighted $C$. For $M=10^6$, the
uncertainty at $3$--$4\,\mathrm{GeV}$ is $\pm0.003$, and the zero of
$C$ is found in at least $99\%$ of the replicas, to
$0.1$--$0.2\,\mathrm{GeV}$.

In a measurement, the bulk reference must exclude the decay products of
the $D$ candidates, and a pseudorapidity gap suppresses short-range
correlations from jets and charm-pair partners, which our calculation
does not contain; with a boost-invariant medium, it also has no
decorrelation in rapidity, which $(3+1)$-dimensional hydrodynamics
predicts for radial flow \cite{Zhu:2026vql}. In the model, the alternative ($|\eta|<0.8$,
$0.2<p_T<3\,\mathrm{GeV}$) and default ($|\eta|<2.4$,
$0.5<p_T<2\,\mathrm{GeV}$) bulk references give $D^0$ values within $0.005$ of each other at
$4$--$5\,\mathrm{GeV}$, and narrowing the charm acceptance to $|y|<0.5$
changes them by at most $0.002$.

The calculation samples the same number of charm pairs in every event
and normalizes each event's spectrum, so each event enters
Eq.~\eqref{eq:bulk-reference} once. A measurement with at most one
reconstructed $D$ meson in most events cannot normalize a spectrum
event by event; it pools the mesons, pairing each with the $[p_T]_B$ of
its event. The pooled estimator,
$\bigl[\mathrm{Cov}(N_b,[p_T]_B)/\langle N_b\rangle-\mathrm{Cov}(N,[p_T]_B)/\langle N\rangle\bigr]/\sigma_B$,
with $N_b$ the number of mesons in bin $b$ and $N$ their total, is
Eq.~\eqref{eq:bulk-reference} with each event weighted by its number of
mesons, on average by its expected yield, for any number of mesons per
event; the pseudo-experiments and $C$ [Eq.~\eqref{eq:appendix-c}]
carry this weighting. Weighting each event of the calculation by its
expected yield changes $v_0^{H|B}(p_T)$ by at most $0.003$ in any bin
and moves the zero of $C$ by less than $0.03\,\mathrm{GeV}$ from the
equal-weight $p_\times$, so a pooled measurement can be compared
directly with the equal-weight results.

\let\oldhref\href
\renewcommand{\href}[2]{\oldhref{#1}{\mbox{#2}}}
\bibliographystyle{elsarticle-num}
\bibliography{refs}
\end{document}